\documentclass[pdflatex,sn-mathphys-num,iicol]{sn-jnl}

\usepackage{graphicx}%
\usepackage{multirow}%
\usepackage{amsmath,amssymb,amsfonts}%
\usepackage{amsthm}%
\usepackage{mathrsfs}%
\usepackage[title]{appendix}%
\usepackage{xcolor}%
\usepackage{textcomp}%
\usepackage{manyfoot}%
\usepackage{booktabs}%
\usepackage{algorithm}%
\usepackage{algorithmicx}%
\usepackage{algpseudocode}%
\usepackage{listings}%

\begin{document}

\title{Beyond homogeneous mixing: saturation and shielding in epidemic models}


\author[1]{\fnm{Juan C.} \sur{Negro}}

\author*[1,2]{\fnm{Guillermo} \sur{Abramson}}\email{guillermo.abramson@ib.edu.ar}

\affil[1]{\orgdiv{Instituto Balseiro}, \orgname{CNEA and Universidad Nacional de Cuyo}, \orgaddress{\street{Av. Bustillo 9500}, \city{Bariloche}, \postcode{R8402AGP}, \country{Argentina}}}

\affil[2]{\orgdiv{Centro At\'omico Bariloche and CONICET}, \orgaddress{\street{Av. Bustillo 9500}, \city{Bariloche}, \postcode{R8402AGP}, \country{Argentina}}}

\abstract{
We investigate how departures from the homogeneous-mixing assumption can be incorporated into low-dimensional epidemic models without introducing explicit spatial or network structure. We propose two modifications of the classical bilinear contagion term that represent complementary mechanisms limiting disease transmission: saturation of the susceptible population effectively accessible to each infected individual, and shielding of infected individuals within an expanding infected domain. Both mechanisms recover the standard incidence term for small populations while departing from it at larger population sizes. We first analyse these extensions in a simple SI model with logistic population growth. The three models share a common locus of endemic equilibria, but differ in their invasion thresholds, equilibrium stability, and dependence of prevalence on the transmission parameter. In particular, the saturation model exhibits a Hopf bifurcation and sustained oscillations in a parameter regime where the well-mixed and shielding models approach stable endemic equilibria. We then apply the same ideas to a more detailed SEIF model that includes environmental transmission. These results illustrate how phenomenological nonlinear incidence functions can alter epidemic dynamics while retaining a low-dimensional mean-field description.}




\maketitle

\section{Introduction}\label{sec1}

The study of the propagation of an infectious agent within a population is of vital importance for understanding its dynamics and, ultimately, for enabling its mitigation and control. The interdisciplinary field of mathematical epidemiology has developed considerably over the century that has elapsed since the work of the pioneers, yet many questions remain open. Classical models of mathematical epidemiology~\cite{anderson1992,murray1993} are based on a continuous evolution of the infectious agent within the population, whose dynamics are also assumed to be continuous and differentiable. Mathematical models of infectious disease transmission provide a framework for understanding epidemic dynamics and identifying the mechanisms that govern their spread \cite{hethcote2000,keeling2005}. A common approach is to represent the population by a set of compartments, such as susceptible, exposed, infected, and recovered individuals, and describe transitions between them through a system of differential equations. 

The mathematical formulation of these models consists of first-order dynamical systems, with as many differential equations as are required to describe the temporal evolution of the aforementioned subpopulations or categories:
\begin{align}
\frac{dx_i}{dt} = f_i(x_1,x_2,\dots, x_i,\dots),
\end{align}
where the functions $f_i$ represent the interactions among them and are generally nonlinear functions of the populations. These compartmental models offer a tractable description of complex processes, and can be extended to incorporate features such as latency, immunity, demographic dynamics, and treatment. Still, it is not difficult to imagine that they constitute a simplification of reality. Some of the peculiarities of many infectious agents can be incorporated into this type of framework, such as latent states (infected but not infectious), vaccination and treatment, demographic effects, and so on. Others require mathematically more sophisticated approaches, such as delays \cite{goncalves2011}, stochastic effects \cite{risau2007}, complex network topologies \cite{kuperman2001}, or mechanisms of spatial transport \cite{abramson2002}.

A central simplifying assumption in many compartmental models is \emph{homogeneous mixing}: individuals are treated as if they can interact with all other individuals in the population, irrespective of their location or social connections. Under this assumption, the rate of new infections is commonly represented by a bilinear contagion (or \emph{incidence}) term, proportional to the product of the susceptible and infectious populations. Although this formulation provides a useful baseline, real contacts are constrained by social and spatial organization. Consequently, the number and distribution of effective contacts need not increase in direct proportion to population size, and departures from homogeneous mixing can alter the qualitative dynamics of an epidemic.

Relaxing this assumption can give rise to a wide variety of phenomena, and it is the focus of the present work. One way to account for such departures is to introduce nonlinear incidence functions. Previous studies have shown that changing the dependence of the transmission rate on the susceptible and infectious populations can produce dynamics that are absent from models with bilinear incidence, including multiple equilibria and sustained oscillations \cite{kuperman2019,capasso1978,liu1987}. An alternative is to represent contact heterogeneity more explicitly, using network-based or spatial models. These approaches can reveal how local interactions shape epidemic spread, but they also introduce additional structural detail and parameters. This raises a useful modeling question: can some effects associated with incomplete mixing be represented through effective transmission laws while retaining a low-dimensional, mean-field description?

Here we investigate two modifications of the conventional bilinear contagion term. The first represents \emph{saturation} in the susceptible population effectively accessible to an infected individual; the second represents \emph{shielding}, whereby infected individuals within the interior of an expanding infected domain contribute less to transmission than those at its boundary. These mechanisms provide distinct ways of limiting the growth of transmission with population size, while recovering the standard bilinear form in the appropriate small-population limit.

We first examine these modifications in a simple susceptible–infected (SI) model with logistic population growth, comparing their equilibria and stability with those of the conventional well-mixed model. We then investigate their consequences in a more detailed SEIF model that includes environmental transmission. Across these models, we focus on how the alternative incidence functions affect epidemic thresholds, endemic prevalence, and the emergence of oscillatory dynamics. Our aim is not to reproduce a particular spatial or network model, but to determine how far effective nonlinear transmission laws can capture changes in epidemic behavior while preserving the simplicity of a low-dimensional mean-field framework.

\section{Well-mixed systems and beyond}

Let us consider a population affected by an infectious disease and
distinguish two subpopulations: susceptible individuals, denoted by
$S$, and infected individuals, denoted by $I$. As a reference case,
we begin with the standard homogeneous-mixing, or well-mixed, assumption: every
individual can potentially interact with every other individual,
so that the rate of new infections is proportional to the product
$S(t)I(t)$. Infected individuals are removed from the susceptible category and instantaneously added to the infected one. We then relax this assumption by modifying the incidence function, while retaining a low-dimensional mean-field description.

The reference model also includes population dynamics. Susceptible individuals reproduce, whereas infected individuals do not contribute to reproduction but do consume resources. Both subpopulations contribute to density-dependent competition, which is represented by a logistic term~\cite{murray1993}. In addition, infected individuals experience disease-induced mortality at rate $\mu$. The resulting model is
\begin{align}
\frac{dS}{dt}
  &= rS\bigl(1-(S+I)\bigr)-\beta SI,
  \label{eq: S WM}\\
\frac{dI}{dt}
  &= \beta SI-\mu I,
  \label{eq: I WM}
\end{align}
where $r$ is the intrinsic growth rate of the susceptible
population, $\beta$ is the transmission parameter, and $\mu$ is
the disease-induced mortality rate. We use dimensionless
population variables, with the carrying capacity normalized to
unity. The bilinear term $\beta SI$ represents the rate at which
susceptible individuals become infected, and transferred from $S$ to $I$ upon infection.

We refer to Eqs.~(\ref{eq: S WM}-\ref{eq: I WM}) as the
\emph{well-mixed model}, which will serve as the reference for
the generalizations introduced below. This is a deliberately
minimal mean-field model: it has no explicit spatial extent,
contact network, or age structure. Its purpose here is to provide
a baseline against which to assess the dynamical consequences
of alternative transmission mechanisms.

\subsection{Beyond homogeneous mixing}

The bilinear contagion of the well-mixed model assumes that every infected individual can come into contact with any susceptible one. It is easy to imagine that this assumption may be exaggerated: it is quite possible that each infected individual does not even have access to the entire susceptible population. In such a case, each infected individual will produce fewer contagion events than those predicted by the well-mixed model, with dynamical consequences worth exploring. Limited access to all susceptibles may arise from different constraints: they may be spatially distant, or belong to a less accessible part of the population's social structure. In such cases, only a fraction of susceptible individuals may be accessible to a given infected individual. Such restrictions can be modeled explicitly by introducing spatial structure~\cite{abramson2002} or a contact network~\cite{kuperman2001}. Here we pursue a complementary approach: we retain the mean-field framework but modify the functional form of the contagion term to represent two distinct mechanisms that limit transmission. We call these mechanisms \emph{saturation} and \emph{shielding}. We explore each one separately as well as both together.

\begin{figure}[t]
\centering{
\includegraphics[width = \columnwidth]{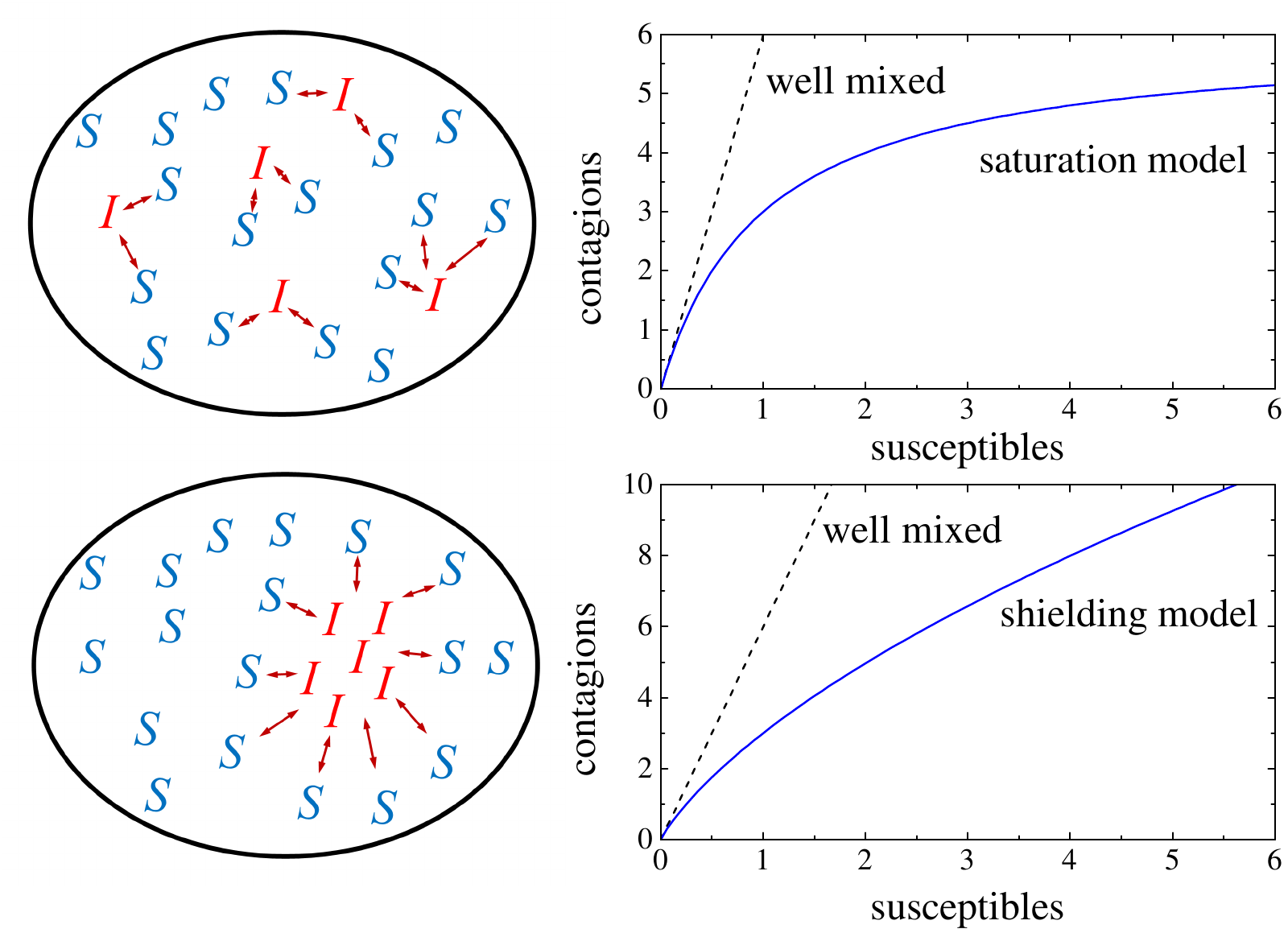}
}
\caption{Schematic motivation and functional form of the
incidence functions. Top: saturation, in which the number of
susceptible individuals effectively accessible to each infected
individual is limited. Bottom: shielding, in which transmission
is attributed primarily to infected individuals near the
boundary of an infected domain. In each panel, the dashed curve
shows the bilinear well-mixed contagion, while the solid curve
shows the corresponding modified incidence. The cartoons are
schematic motivations only: neither saturation nor shielding
introduces explicit spatial structure or discrete individuals
into the mathematical model. Parameters are $\beta=1$ and
$I=6$.}
\label{fig:models}
\end{figure}

\subsubsection*{Saturation}

Suppose that, when the susceptible population is small, each
infected individual can potentially contact all susceptibles.
The transmission rate per infected individual then increases
approximately linearly with $S$, as in the well-mixed model.
As $S$ grows, however, the number of susceptible individuals
effectively accessible to each infected individual may become
limited. The contagion rate should then grow more slowly than
$S$, and eventually saturate. Figure~\ref{fig:models} (top-left) represents the situation schematically.

We represent this effect by replacing the bilinear incidence,
$\beta SI$, with the following contagion term:
\begin{equation}
C_{\mathrm{sat}}(S,I)
  = \frac{SI}{S+\beta^{-1}}
  = \frac{\beta SI}{1+\beta S}.
\label{eq: incidence sat}
\end{equation}
For $\beta S\ll 1$, this expression reduces to
$C_{\mathrm{sat}}\simeq\beta SI$, recovering the
well-mixed contagion at small $S$. In contrast, for
$\beta S\gg 1$, it approaches $I$: the total contagion rate
saturates as the susceptible population increases. This
functional form therefore represents a finite effective
susceptible population accessible to each infected individual
(see Fig.~\ref{fig:models}, top). It is worth noting that, in the conventional incidence term $\beta SI$, $\beta$ has units of inverse time if $S$ and $I$ are dimensionless population fractions. The proposed modification, Eq.~(\ref{eq: incidence sat}) requires that $\beta$ is also dimensionless, so that the units match. This can be achieved by non-dimensionalizing also the time variable, besides the populations. We will not further stress this matter, but it is worth having it in mind. The same argument applies, of course, to our other extension discussed below.

The resulting system, which we call the \emph{saturation model},
is
\begin{align}
\frac{dS}{dt}
  &= rS\bigl(1-(S+I)\bigr)
     -\frac{SI}{S+\beta^{-1}},
  \label{eq: S sat}\\
\frac{dI}{dt}
  &= \frac{SI}{S+\beta^{-1}}-\mu I.
  \label{eq: I sat}
\end{align}
Saturating interaction terms have a long history in mathematical biology, including epidemic models~\cite{capasso1978,liu1987} and predator-prey models in which consumption is limited by handling or processing capacity~\cite{kuperman2019}, which are generally regarded as more realistic than the basic Lotka-Volterra model \cite{murray1993}. Here, saturation is used specifically to represent limited access to susceptible individuals.

\subsubsection*{Shielding}

A different limitation arises if, since the population is not well mixed, infected individuals form an expanding domain within the population. In this picture, infected individuals near the interface between the infected and susceptible populations can transmit the disease, whereas those in the interior are ``shielded'', and less likely, or unable, to contact susceptibles, as illustrated in Fig.~\ref{fig:models} (bottom left). We refer to this mechanism as \emph{shielding}.

To motivate a simple functional form within the mathematical convenience of a mean-field approach, suppose that the infected domain is compact and approximately uniform. In a spatial domain of dimension $d$, its volume scales as $I$, whereas its boundary measure scales as $I^{(d-1)/d}$. The fraction of infected individuals able to transmit may therefore grow more slowly than the total infected population. In two dimensions, the number of individuals near the boundary scales approximately as $\sqrt{I}$. This geometric argument motivates an incidence function that is linear in $I$ when the infected population is small but grows as $\sqrt{I}$ when it is large.

We model this effect by replacing the contagion term $\beta SI$ with
\begin{equation}
C_{\mathrm{shield}}(S,I)
  = \frac{SI}{\sqrt{I}+\beta^{-1}}
  = \frac{\beta SI}{1+\beta\sqrt{I}}.
\label{eq: incidence shield}
\end{equation}
When $\beta\sqrt{I}\ll 1$, the incidence approaches $\beta SI$, as in the well-mixed model. When $\beta\sqrt{I}\gg 1$, it instead scales as $S\sqrt{I}$. Thus, the contribution of the infected population to transmission grows sublinearly at large $I$ (Fig.~\ref{fig:models}, bottom right).

The resulting \emph{shielding model} is:
\begin{align}
\frac{dS}{dt}
  &= rS\bigl(1-(S+I)\bigr)
     -\frac{SI}{\sqrt{I}+\beta^{-1}},
  \label{eq: S shield}\\
\frac{dI}{dt}
  &= \frac{SI}{\sqrt{I}+\beta^{-1}}-\mu I,
  \label{eq: I shield}
\end{align}
where the parameters $r$, $\beta$, and $\mu$ retain the same meanings as in the well-mixed model, allowing direct comparisons between the systems.

The saturation and shielding models thus represent different possible causes of incomplete mixing: the first limits the number of susceptible individuals effectively accessible to each infected individual, whereas the second limits the number of infected individuals effectively participating in transmission. Neither model contains explicit spatial coordinates or discrete individuals; the proposed mechanisms enter only through the incidence functions. We study the two modifications separately and also consider a model combining both effects.

\section{Results}

We have analyzed the behavior of the well-mixed, saturation, and shielding models through the study of their equilibria, linear stability, and numerical
trajectories. The analytical expressions of the characteristic equations are rather involved, so that it is more illustrative to plot the real part of the eigenvalues as a function of a representative parameter. Unless otherwise stated, we use $r=1.15$ and $\mu=0.6$, and vary the contagion rate, $\beta$, as the
control parameter. The qualitative behaviors described below
persist over a range of parameter values, although the locations
of the bifurcations and the quantitative differences between
models depend on the parameters.

\subsubsection*{Equilibria and stability}

\begin{figure}[t]
\centering{
\includegraphics[width = \columnwidth]{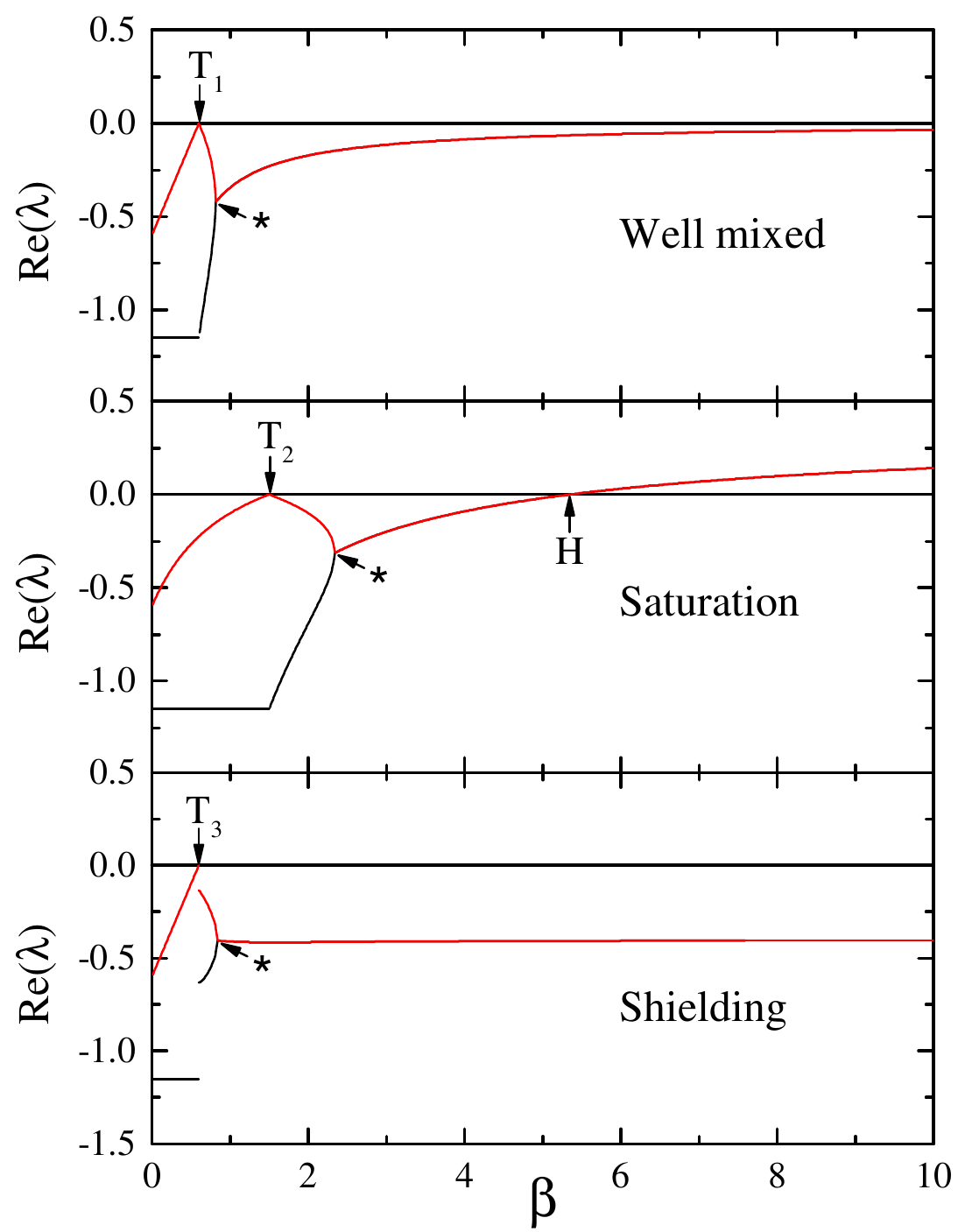}
}
\caption{Real parts of the eigenvalues of the relevant equilibrium branches as functions of the contagion parameter $\beta$. The asterisks mark transitions from stable nodes to stable spirals, and H marks the Hopf bifurcation in the saturation model. Beyond H, the endemic equilibrium is unstable and a stable limit cycle emerges. In all cases, $r=1.15$, $\mu=0.6$; the structure remains the same for a very wide range of these parameters.}
\label{fig:eigen}
\end{figure}

The three models share the empty state $(0,0)$ and the disease-free state $(1,0)$ as equilibria. Above their respective invasion thresholds, they also admit an endemic state, i.e. an equilibrium for which $S>0$ and $I>0$.  The empty equilibrium is always unstable, while the other two are stable for different regimes, as shown in Fig.~\ref{fig:eigen}. For sufficiently small $\beta$, the disease-free equilibrium is stable, so that small introductions of infection decay. As $\beta$ increases, each model undergoes a transcritical bifurcation at which the disease-free equilibrium exchanges stability with the endemic branch. The corresponding threshold is marked by $T_i$ in Fig.~\ref{fig:eigen}, where the subscript identifies the model.

Beyond this threshold, the endemic equilibrium is initially a stable node. As $\beta$ increases further, its eigenvalues become complex, and the equilibrium becomes a stable spiral. These transitions are indicated by asterisks in Fig.~\ref{fig:eigen}. The well-mixed and shielding models retain a stable endemic equilibrium throughout the parameter range shown. The saturation model behaves differently: at a higher value of $\beta$, its endemic equilibrium undergoes a Hopf bifurcation (marked H), giving rise to a stable limit cycle. Thus, in the parameter regime considered, the saturation model supports sustained oscillations that are absent from the corresponding well-mixed and shielding models. It also requires a larger value of the contagion rate $\beta$ to sustain a
persistent infected state.

\begin{figure}[t]
\centering{
\includegraphics[width = \columnwidth]{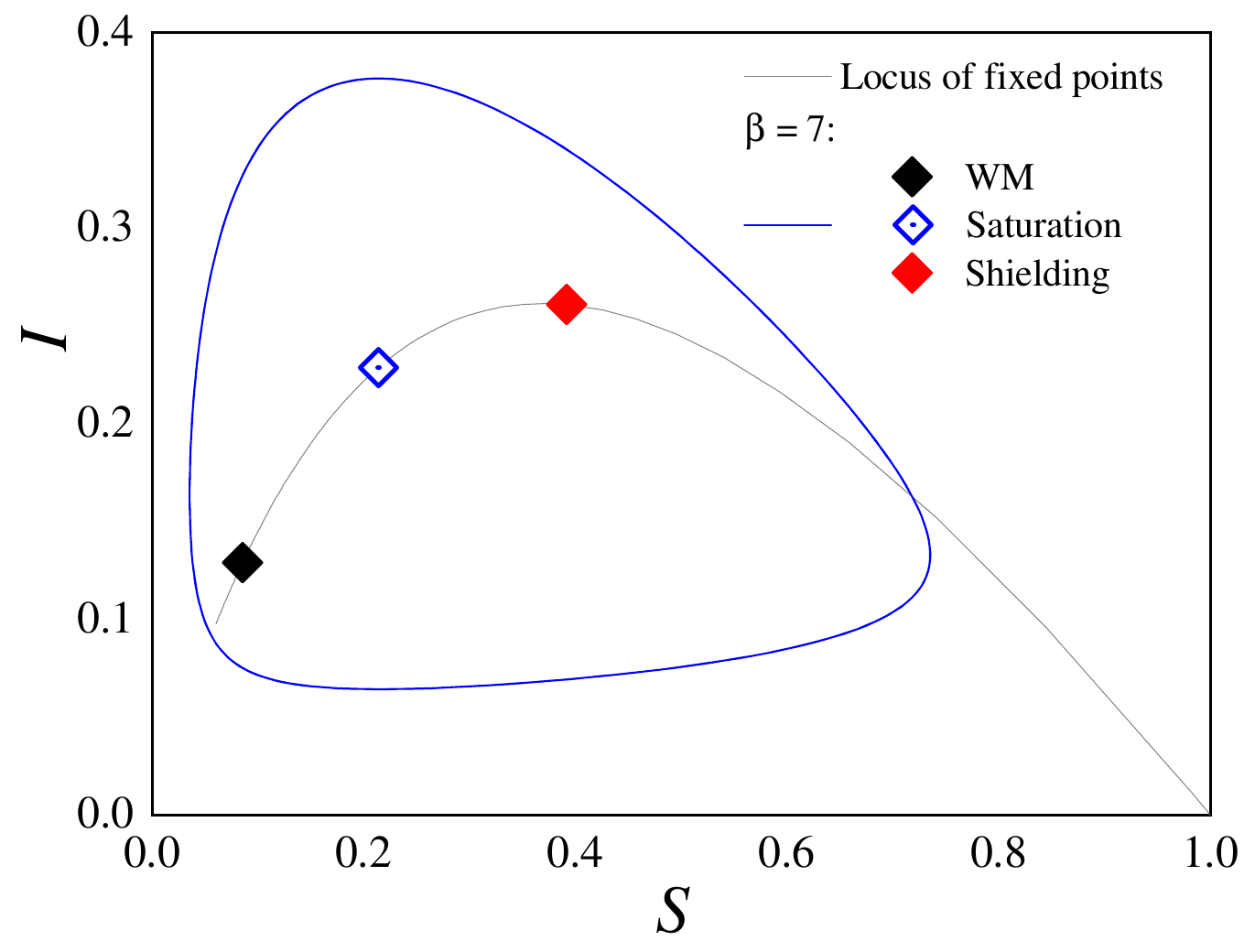}
}
\caption{Black: Locus of the equilibria (of the three models) in phase space, for $b\in(0,10)$. Diamonds: The fixed points corresponding to $\beta=7$ (the hollow one is unstable). Blue: The limit cycle of the saturation model, corresponding to the hollow blue diamond (time increases counterclockwise in the cycle). In all cases, $r=1.15$, $\mu=0.6$.}
\label{fig:eq}
\end{figure}

\subsubsection*{Equilibrium structure in phase space}

Figure~\ref{fig:eq} shows examples of the equilibria for the three models, and the comparison contains several unexpected behaviors. A notable result is that the equilibria lie on the same curve in the $(S,I)$ phase plane, even though their locations along this curve correspond to different values of $\beta$ in the different models (ranging from $\beta=0$, corresponding to the disease-free state at $(1,0)$, to $\beta=10$ at the leftmost tip of the black line). This common locus follows from the equilibrium conditions, since from either model, the condition $dI/dt=0$ implies that the rate of contagion equals the rate of disease removals:
\begin{equation}
C(S,I) = \mu I.
\end{equation}
Now, from the susceptibles equilibrium:
\begin{equation}
rS\bigl(1-(S+I)\bigr) - C(S,I) = 0.
\end{equation}
Together, these two equations imply that 
\begin{equation}
rS\bigl(1-(S+I)\bigr)=\mu I.
\label{eq: endemic locus}
\end{equation}
Consequently, the relation between $S$ and $I$ along the endemic branch is independent of the particular incidence function. The three models differ in how the control parameter $\beta$ maps onto this common curve, and in the stability of the corresponding equilibria.

The diamonds in Fig.~\ref{fig:eq} mark the equilibria at $\beta=7$ for the three models. At this value, the well-mixed (black) and shielding (red) models approach stable spirals, whereas the endemic equilibrium of the saturation model (blue) is unstable and is surrounded by the stable limit cycle (blue line) born at the Hopf bifurcation. The cycle illustrates why equilibrium locations alone do not fully characterize the dynamics: the infected population in the saturation model oscillates around the unstable equilibrium rather than settling to it.

\subsubsection*{Dependence of prevalence on transmission}

\begin{figure}[t]
\centering{
\includegraphics[width = \columnwidth]{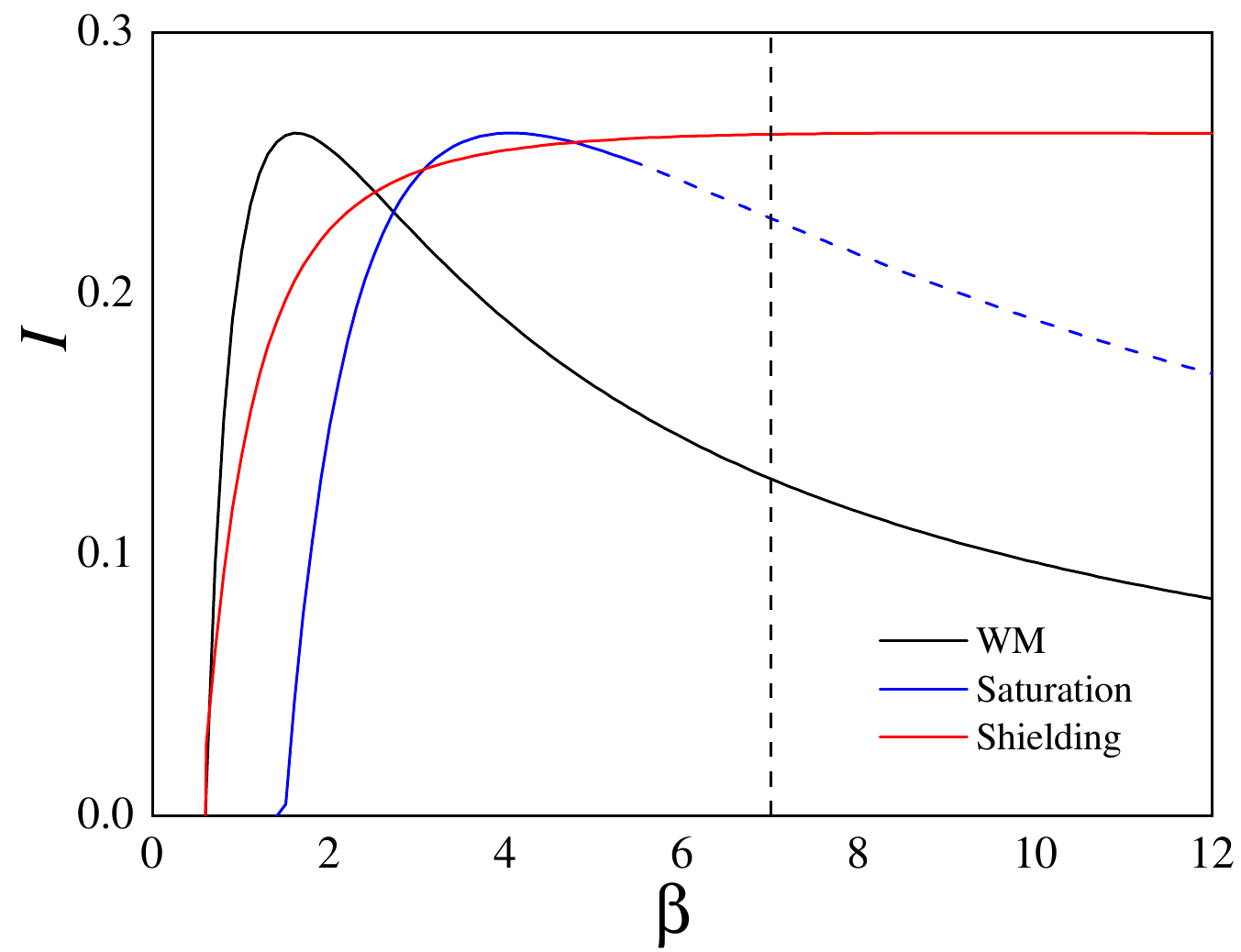}
}
\caption{Infected subpopulation for the three models, as a function of the contagion parameter, $\beta$. The vertical dashed line at $\beta=7$ corresponds to the diamonds of Fig.~\ref{fig:eq}. The dashed part of the blue curve (saturation model) corresponds to the unstable equilibrium in the regime of the limit cycle. In all cases, $r=1.15$, $\mu=0.6$.}
\label{fig:inf}
\end{figure}

It is also worth noting that the size of the infected phase has a nontrivial dependence on the contagion rate, as illustrated in Fig.~\ref{fig:inf} for the value $\beta=7$ shown by the diamonds in Fig.~\ref{fig:eq}. The dependence is not necessarily monotonic. In the well-mixed and saturation models, increasing transmission can eventually reduce the equilibrium prevalence. The reason for this is the nonlinearity of the models: the infected need susceptible to spread in the system. A larger transmission rate does not simply produce more infection, but it can also deplete the susceptible population more rapidly, thereby limiting subsequent transmission. In the shielding model, by contrast, the equilibrium prevalence increases monotonically over the range shown and approaches a saturating value at large $\beta$.

A further counterintuitive result is that, over part of the parameter range (namely, large $\beta$, as exemplified by the diamonds in Fig.~\ref{fig:eq}), the saturation and shielding models support higher equilibrium prevalence than the well-mixed model, and end up with \emph{more} infected than the systems with homogeneous mixing.
Although both modifications reduce the effective contribution of some individuals to transmission, they also change the relationship between $\beta$ and the equilibrium populations. For small values of $\beta$ (but in a very limited range), it is certainly the well-mixed model the one that ensures more pairwise contacts, more contagions, and a larger incidence. But then several crossovers ensue, and the resulting prevalence therefore cannot be inferred simply from whether the contagion rate is smaller at a fixed pair $(S,I)$.

For the saturation model, the equilibrium branch becomes unstable after the Hopf bifurcation. The dashed segment in Fig.~\ref{fig:inf} consequently represents unstable equilibria, not the long-term prevalence of a stable endemic state. In this regime, the number of infected individuals varies periodically and can be either above or below the equilibrium prevalences of the other models during a cycle. These results show that changing the incidence function can alter not only the epidemic threshold, but also the stability of the endemic state and the response of prevalence to transmission strength.

\subsection{Further models}

In the previous section we applied our proposed generalizations of the homogeneous mixing hypothesis to a very simple epidemic model, with just a susceptible and an infected phases. In most realistic situations, epidemic systems require more involved models~\cite{anderson1992,murray1993}. We next investigate whether the effects identified in the SI model persist in a more elaborate system. We analyze the implications of the relaxation of well-mixing in a case previously studied by one of us: a parasitic disease in South American wild camels~\cite{gonzalez2024}. The dynamics of the disease require the existence of an infected state intermediate between the susceptibles and the infected. We call they ``exposed'' ($E$), comprising those animals that have been infected, but have not yet developed the disease. Many infectious agents have such a state, where the infected are incubating the clinical manifestations of the infection, including the capacity to transmit the infection. Their source, then, are the contagions between susceptibles and infected, and eventually they become infected at a certain rate. The system also includes an environmental cache of infection agents, called ``fomites'' ($F$). These are deposited in the environment by the infected, where they become an additional source of infection for the susceptible, and decay at a constant rate. 

Under the homogeneous-mixing assumption, the model is
\begin{align}
\frac{dS}{dt}
  &= r(S+E)\bigl(1-(S+I+E)\bigr)
     -\beta SI-\beta_f SF,
  \label{seif:S}\\
\frac{dE}{dt}
  &= \beta SI+\beta_f SF-\gamma E,
  \label{seif:E}\\
\frac{dI}{dt}
  &= \gamma E-\mu I,
  \label{seif:I}\\
\frac{dF}{dt}
  &= \rho I-\omega F,
  \label{seif:F}
\end{align}
where the new parameters $\beta_f$ for the fomites' indirect transmission of the infection, $\gamma$ for the change from exposed to infected, $\rho$ for the formation of fomites by infected, and $\omega$ for the decay of fomites, have been introduced. Most of these parameters can usually be approximated by the inverse of the mean time of the corresponding process. As in the SI model, $\mu$ denotes disease-induced mortality. The logistic term accounts for reproduction by susceptible and exposed individuals and density-dependent competition among $S$, $E$, and $I$.

We introduce saturation and shielding by modifying the direct transmission term $\beta SI$ in Eqs.~(\ref{seif:S}) and (\ref{seif:E}), using the same incidence functions as in the SI model. We leave the environmental transmission term $\beta_f SF$ unchanged, since the model assumes that fomites are distributed homogeneously in the environment. We also consider a model combining saturation and shielding. The resulting systems are studied numerically, as their dynamics are not readily characterized by analytical solutions.

\subsubsection*{Bifurcations and oscillations}

\begin{figure}[t]
\centering{
\includegraphics[width = \columnwidth]{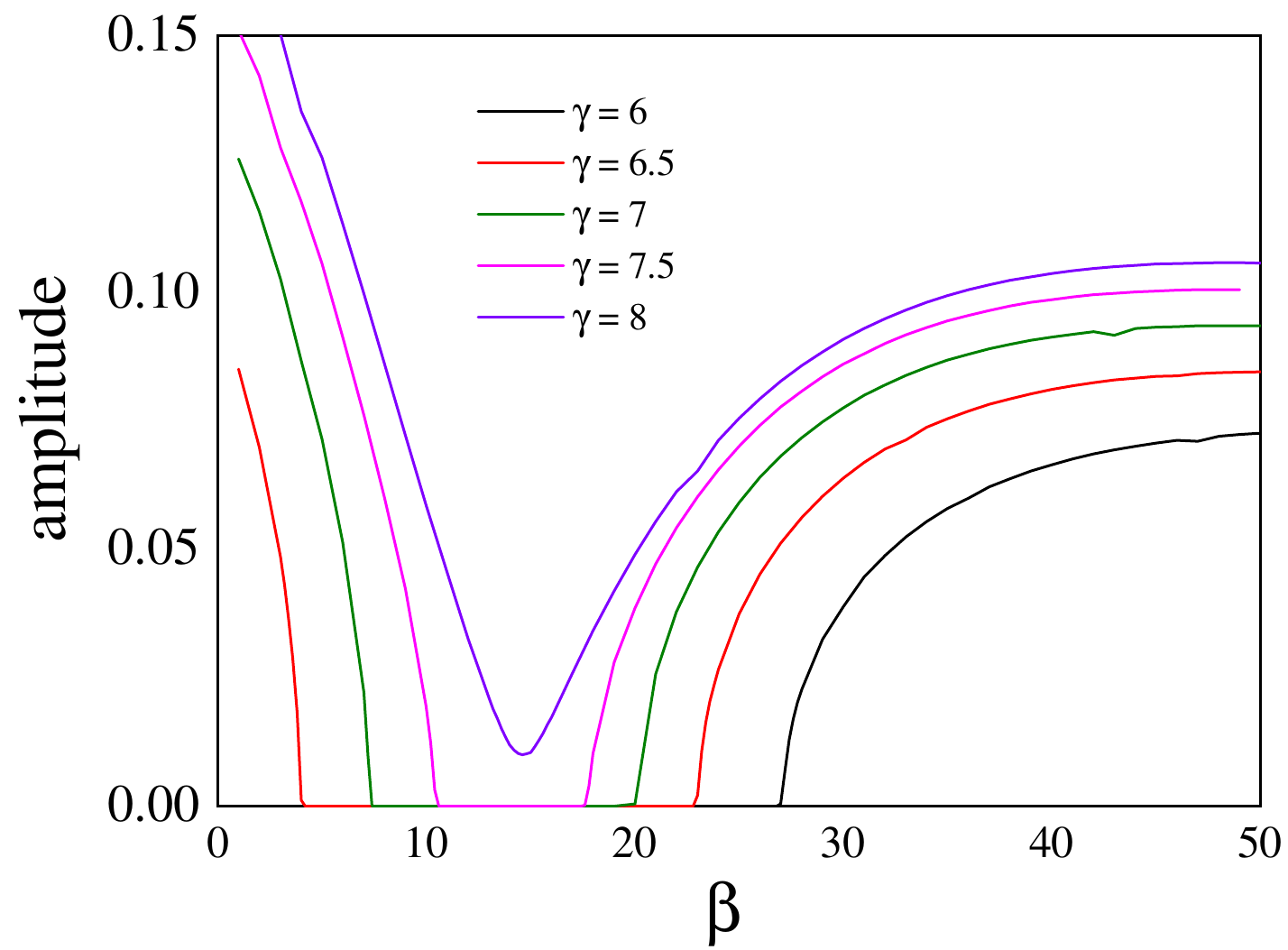}
}
\caption{Bifurcation diagram as a function of the contagion rate, $\beta$. Each curve shows the amplitude of the infected oscillation (maximum minus minimum) from numerical solutions of Eqs.~(\ref{seif:S}-\ref{seif:F})-, for different values of the rate $\gamma$. Positive amplitudes correspond to limit cycles in the phase space. Shallow irregularities of the curves are artifacts from the numerical solutions. In all cases, $r=1.5$, $\mu=1.6$, $\rho=1.5$, $\omega=1$, $\beta_f=10$.}
\label{fig:hopf}
\end{figure}

As an example of the novel behaviors that a more complete model can display, we show in Fig.~\ref{fig:hopf} a numerical bifurcation diagram for the well-mixed SEIF model, with $\beta$ as the control parameter and several values of the exposed-to-infected transition rate $\gamma$. The plotted quantity is the amplitude of the oscillation in the infected population; positive amplitude indicates a periodic solution, whereas zero amplitude corresponds to a fixed point.

For the parameter sets shown, the system can undergo two Hopf bifurcations as $\beta$ varies, delimiting a region in which a stable limit cycle exists. Near the bifurcation points, the oscillation amplitude exhibits a square-root dependence of the form
\begin{equation}
A \propto |\beta-\beta_c|^{1/2},
\label{eq: hopf scaling}
\end{equation}
consistent with the local amplitude scaling of a generic Hopf bifurcation. The two bifurcations bound an intermediate parameter region in which the stable fixed point reappears. For larger values of $\gamma$, this intermediate region disappears and the two oscillatory branches meet. The resulting transition resembles a transcritical bifurcation of cycles, as discussed in a predator--prey context in~\cite{kuperman2019}.

\begin{figure}[t]
\centering{
\includegraphics[width = \columnwidth]{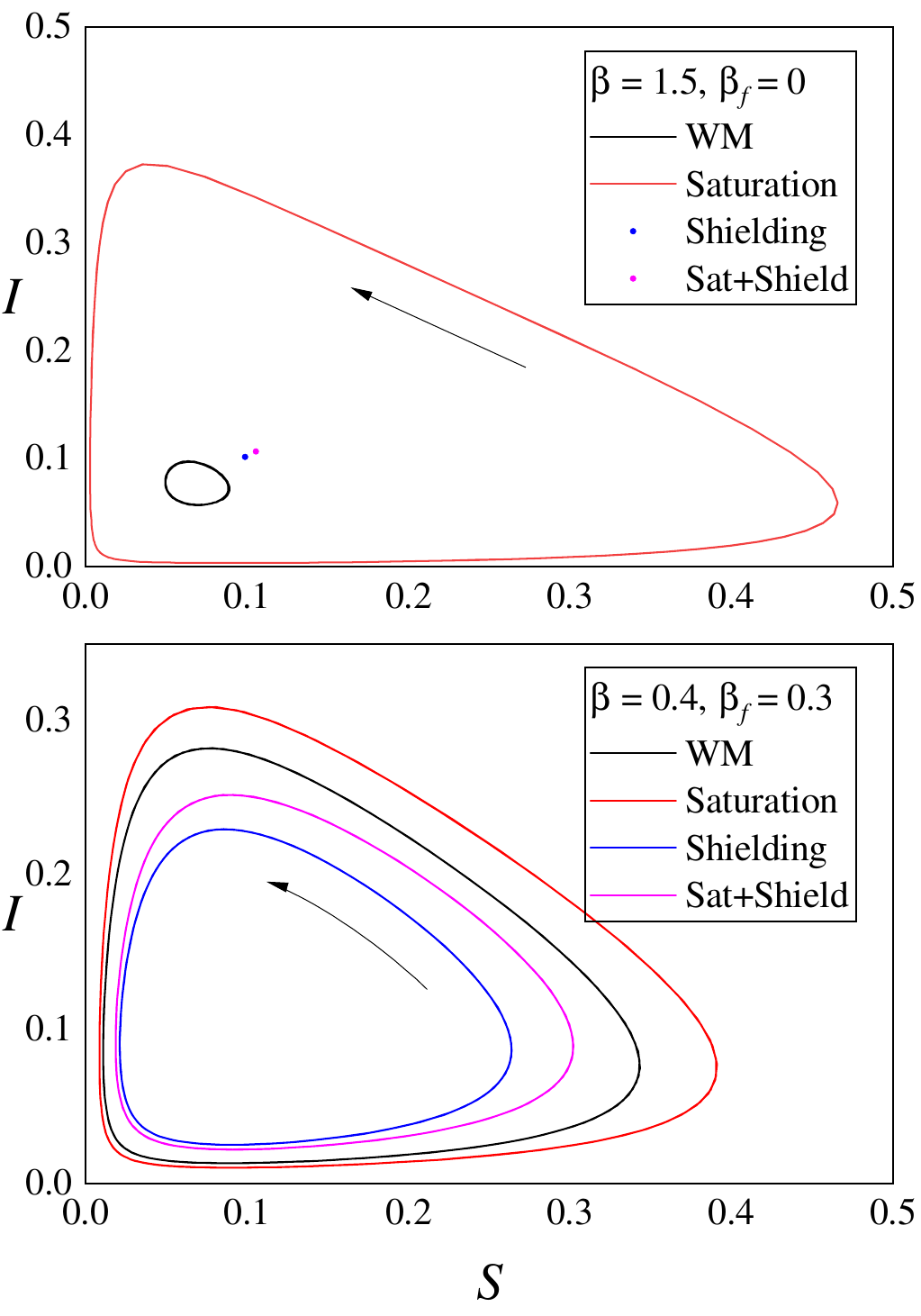}
}
\caption{Trajectories in the $(S,I)$ reduced phase space, for the well-mixed model and its extensions (the arrows show the direction of time). Top: $\beta_f=0$ (no indirect transmission by fomites), $\beta=1.5$; bottom: $\beta_f=0.3$, $\beta=0.4$. Other parameters: $r=0.11$, $\mu=0.1$, $\rho=0.5$, $\omega=0.2$.}
\label{fig:seif}
\end{figure}

\subsubsection*{Comparison of the four contagion models}

Finally, Fig.~\ref{fig:seif} compares trajectories in the reduced $(S,I)$ phase plane for the well-mixed, saturation, shielding, and combined saturation-shielding models, exemplifying the peculiar role of cycles in these systems. Because the SEIF system has four dynamical variables, these curves are projections of trajectories onto the $(S,I)$ plane; they do not, by themselves, represent the full phase-space dynamics.

In the top panel we have set $\beta_f=0$, so transmission occurs only through direct contact, with $\beta=1.5$. The well-mixed model has a small limit cycle (black) surrounding an unstable spiral. It is remarkable that, for the same set of parameters, the other models have a larger infected population, despite the fact that they in principle \emph{reduce} the chances of contagion (the fixed points shown are stable spirals, not shown). The saturation model, besides, exhibits a much larger cycle that approaches the axes closely. Thus, in this example, the shielding mechanism (both alone, shown in blue, and in combination with saturation, in magenta) suppresses the oscillations present in the well-mixed model, while saturation produces a much larger oscillation.

The large cycle corresponding to the saturation model approaches states with very small susceptible or infected populations. In a finite-population stochastic model, demographic fluctuations could make extinction more likely in this regime. This possibility is not captured by the deterministic equations considered here and warrants further investigation.

The lower panel of Fig.~\ref{fig:seif} includes environmental transmission, with $\beta_f=0.3$ and $\beta=0.4$. For these parameters, all four models exhibit stable limit cycles. The saturation model has a larger cycle than the well-mixed model, whereas the shielding and combined models have smaller cycles lying inside the well-mixed trajectory in the projected phase plane. The effect of the modified incidence functions is therefore not universal. Depending on the other transmission routes and model parameters, they may enhance, suppress, or qualitatively change oscillatory dynamics.

Taken together, the SI and SEIF results show that the functional form of the contagion rate can have consequences beyond a quantitative change in transmission. Saturation and shielding can shift epidemic thresholds, change the dependence of prevalence on transmission strength, and alter whether the long-term dynamics converge to an equilibrium or approach a limit cycle. These effects persist in a model that includes both an exposed compartment and environmental transmission, although their specific outcomes depend on the parameter regime.

\section{Conclusions}

The homogeneous-mixing assumption is a convenient starting point in
mathematical epidemiology, but it can overestimate the opportunities
for contagion when individuals have access to only a restricted
fraction of the susceptible population. In this work, we have explored
two ways of relaxing this assumption without introducing explicit
spatial coordinates or a network of contacts. Both approaches modify
the bilinear incidence term while preserving its standard form at low
population densities. The saturation mechanism limits the number of
susceptibles effectively accessible to each infected individual,
while the shielding mechanism reduces transmission by assuming that
only infected individuals near the boundary of an infected core
effectively contribute to contagion. These modifications provide
simple, phenomenological extensions of the nonlinear incidence
functions studied in epidemic modeling
\cite{capasso1978,liu1987}.

Despite their simplicity, the resulting models exhibit remarkable qualitative
changes in their dynamics. In the SI model with logistic population
growth, the three formulations share the same basic sequence of
disease-free and endemic equilibria, but differ in the parameter
values at which transitions occur, as well as in the stability of the endemic
state. In particular, the saturation model undergoes a Hopf
bifurcation and develops sustained oscillations over a range of
transmission rates in which the well-mixed and shielding models
approach stable endemic equilibria. The endemic prevalence also
depends non-monotonically on the transmission rate in some regimes.
Consequently, limiting transmission does not necessarily imply a
smaller infected population: depending on the parameter values, either one of the 
modified models can support a larger infected population than the
well-mixed model. Once oscillations develop, of course, comparisons based only
on equilibrium prevalence become insufficient, since the infected
population varies periodically and can alternately exceed or fall
below the corresponding well-mixed value.

A further result is that the endemic equilibria of the three SI models lie on the same curve in the $(S,I)$ phase plane. This common locus of physically admissible endemic equilibria follows from the balance between demographic growth and disease-induced mortality at equilibrium, rather than from the particular form of the incidence function. The transmission mechanism determines which point on this curve is selected for a given value of the transmission rate, and whether that equilibrium is stable, but not the curve itself. This provides a useful distinction between the location of possible endemic states and the dynamics that select among them.

We have also examined the consequences of these modifications in a
SEIF model that includes an exposed subpopulation and environmental
transmission through fomites. Our numerical results show that the
effects of saturation and shielding persist in a more elaborate
epidemic system, although their consequences depend on the other
transmission and demographic processes. In particular, the two limiting
mechanisms can alter the existence and size of oscillations, and
shielding can suppress cycles that occur in the corresponding
well-mixed model for some parameter choices. Conversely, saturation
can produce large-amplitude cycles that approach the boundaries of
the physically accessible region. In a stochastic or individual-based
realization, such excursions could make extinction more likely, an
effect that deterministic mean-field equations cannot capture
directly.

The main purpose of these models is not to replace spatially explicit
or network-based descriptions of epidemics, which can represent
contact patterns in greater detail
\cite{kuperman2001,abramson2002}. Rather, they offer a low-dimensional
way to investigate how departures from homogeneous mixing may affect
epidemic dynamics when detailed information is unavailable or
when a tractable mean-field description is desirable. Their
simplicity also makes the mechanisms transparent and allows their
consequences to be compared directly with those of the standard
contagion term.

Several questions remain open. The functional forms used here should
be confronted with empirical data or with simulations of spatial and
network models to establish the regimes in which they provide useful
effective descriptions. Their parameters may depend on population
density, spatial dimension, contact structure, and the spatial
distribution of infectious individuals. In particular, the square-root
scaling in the shielding term corresponds to a two-dimensional
boundary-to-volume argument; other spatial settings may require a
different exponent. A systematic analysis of the bifurcation
structure, including the robustness of the oscillatory regimes, would
also clarify the range of conditions under which these effects arise.

Taken together, our results show that the form of the incidence
function is not merely a quantitative detail of an epidemic model.
Even within a low-dimensional mean-field framework, changing how
effective contacts depend on the susceptible and infected populations
can alter epidemic thresholds, endemic prevalence, and the emergence
of sustained oscillations. Accounting for restricted access and
shielding can therefore be important when interpreting the predictions
of well-mixed epidemic models.




\section*{Acknowledgements}

This research was partially supported by Consejo Nacional de Investigaciones Cient\'{\i}ficas y T\'ecnicas, Argentina (CONICET, PIP 112-2022-0100160 CO).

\bibliography{beyond}

\end{document}